\documentclass[11pt,letterpaper]{article}
\usepackage[T1]{fontenc}
\usepackage{lmodern,amsmath,amsthm,amssymb,microtype,enumitem}
\usepackage[margin=1in,top=.95in,bottom=.95in]{geometry}
\usepackage{tikz}
\usepackage[hidelinks,hyperfootnotes=false]{hyperref}
\hypersetup{pdftitle={Polynomial-Time Fixed-Point Computation in Every Fixed lp Norm},
 pdfauthor={Chenglin Fan, Jeonseong Kim}}
\setlist{leftmargin=*,itemsep=3pt,topsep=5pt}
\newtheorem{theorem}{Theorem}
\newtheorem{lemma}[theorem]{Lemma}
\newcommand{\eps}{\varepsilon}
\newcommand{\E}{\mathbb E}

\newcommand{\ceil}[1]{\lceil #1\rceil}
\newcommand{\poly}{\operatorname{poly}}
\newcommand{\sgn}{\operatorname{sgn}}
\newcommand{\topic}[1]{\par\medskip\noindent\textbf{#1.}\enspace}
\begin{document}
\begin{center}
{\LARGE\bfseries Polynomial-Time Fixed-Point Computation\\[4pt] in Every Fixed \(\ell_p\) Norm\par}
\medskip
{\large Chenglin Fan\qquad Jeonseong Kim\par}
\begingroup
\renewcommand{\thefootnote}{}
\footnotetext{Authors are listed in alphabetical order.}
\endgroup
\end{center}
\begin{abstract}
We give a deterministic polynomial-time algorithm for computing approximate fixed points of nonexpansive maps of the unit cube in every fixed $\ell_p$ norm with $1\le p<\infty$. Given oracle access to $F:[0,1]^n\to[0,1]^n$, the algorithm finds a point $x$ satisfying $\|F(x)-x\|_1\le\varepsilon$ in time polynomial in $n$ and $\log(1/\varepsilon)$. This extends the result of Daskalakis, Farina and Zhang for even integers $p$ to all fixed finite exponents on the cube. For any fixed integer $B\ge 2$, one algorithm works for every $p\in\{1\}\cup[1+1/B,B]$ without being given~$p$.
\end{abstract}

\section{Introduction}
Banach's fixed point theorem~\cite{banach} guarantees that a contraction $F$ of a complete metric space has a unique fixed point, and its proof gives an algorithm for finding it. Starting from any $x_0$, one simply iterates $x_{t+1}=F(x_t)$. How long this takes depends on the contraction factor. For instance, if
\[
                       F(x)=(1-2^{-b})x,\qquad x\in[0,1],
\]
then starting at $x_0=1$ it takes $\Theta(2^b)$ iterations to obtain $|F(x_t)-x_t|\le 2^{-b-1}$. Yet for any contraction of the interval, bisection attains the same accuracy in $O(b)$ evaluations, since the sign of $F(x)-x$ determines on which side of $x$ the fixed point lies.

For contractions of the cube, polynomially many evaluations suffice in every $\ell_p$ norm~\cite{cly24,hlsw}. The challenge is to compute the query points efficiently. For even integers $p$, Daskalakis, Farina and Zhang~\cite{dfz} gave a polynomial-time algorithm for nonexpansive maps by exploiting the fact that $|t|^p$ is a polynomial.

On the cube we extend this result to all fixed finite exponents. Together with the maximum-norm algorithm of~\cite{max}, this gives the following theorem. Recall that $F$ is \emph{nonexpansive} in $\ell_p$ if $\|F(x)-F(y)\|_p\le\|x-y\|_p$ for all $x,y\in[0,1]^n$.

\begin{theorem}\label{thm:main}
Fix $1\le p\le\infty$. Given evaluation access to an $\ell_p$-nonexpansive map $F:[0,1]^n\to[0,1]^n$ and $0<\eps<1$, a deterministic algorithm returns a dyadic point $x$ among its queries such that
\[
                            \|F(x)-x\|_p\le\eps .
\]
For $L=1+\ceil{\log_2(n/\eps)}$, the algorithm uses $\poly_p(n,L)$ evaluations and $\poly_p(n,L)$ bit operations outside the oracle, including all bits exchanged with it.
\end{theorem}

The finite-exponent result is uniform in the following sense. Given an integer $B\ge2$, the algorithm works whenever $F$ is nonexpansive for some
\[
                         p\in\{1\}\cup[1+1/B,B].
\]
The cost is $\poly_B(n,L)$ and the output satisfies $\|F(x)-x\|_1\le\eps$ even though the algorithm is given no information about $p$ beyond this promise.

\par\penalty-300\begingroup\interlinepenalty=10000
\topic{Model}
We take $\eps$ to be a power of two, rounding down if necessary and accounting separately for the cost of reading the input. At a dyadic point $x$ and precision $b$, the oracle returns a point of the cube with $b$ fractional bits per coordinate and maximum error at most $2^{-b}$. The full running time is polynomial whenever the oracle runs in time polynomial in $b$ and the bit length of $x$.\par\endgroup

For a contraction with known Lipschitz bound $\lambda<1$ and fixed point $z^*$, applying Theorem~\ref{thm:main} with tolerance $(1-\lambda)\eps$ gives $\|x-z^*\|_p\le\eps$, since $(1-\lambda)\|x-z^*\|_p\le\|x-F(x)\|_p$.

\topic{Related work}
When the metric is part of the input, the search problem \textsc{Banach} of Daskalakis, Tzamos and Zampetakis~\cite{dtz} is CLS-complete. For fixed norms on the cube, Chen, Li and Yannakakis~\cite{cly24} obtained a polynomial query bound for the maximum norm. Haslebacher, Lill, Schnider and Weber~\cite{hlsw} gave a bound of $O(n^2(\log(1/\eps)+\log(1/(1-\lambda))))$ queries for a $\lambda$-contraction in any $\ell_p$ norm. The even-exponent algorithm of Daskalakis, Farina and Zhang~\cite{dfz} runs in time polynomial in $p$ as well and applies to well-described compact convex sets.

In fixed dimension $k$, Chen, Li and Yannakakis~\cite{cly} gave an $O(\log^{\lceil k/2\rceil}(1/\eps))$-time algorithm for both $\ell_1$ and $\ell_\infty$. Their decomposition theorem for $\ell_\infty$ appears in~\cite{cly,clydecomp}. For variable dimension, Soleymani and Farina~\cite{sf} obtained a quasipolynomial time bound for $\ell_\infty$. We use the polynomial bit bound of OpenAI~\cite[Theorem~8]{max} for this case.

This work was motivated by the study of ARRIVAL in~\cite{arrival}. Haslebacher~\cite[Section~4]{hasarrival} reduced ARRIVAL and its multi-token generalization G-ARRIVAL to finding an approximate fixed point of an $\ell_1$-contraction on the cube.

\subsection{Overview of the proof}
Suppose for simplicity that $F$ is a strict contraction whose fixed point $z^*$ lies on a finite grid. In one dimension bisection locates $z^*$ one bit at a time. In higher dimensions we can work with much less information. In each unsuccessful round we find sets $S_i$ of small weight on the individual axes such that
\[
                              z_i^*\in S_i\qquad\text{for some }i .
\]
The index $i$ may change from round to round, and we need never identify it. Give each grid position on each axis unit weight. If the sets $S_i$ together carry at most $1/(4n)$ of the total weight, doubling all weights in these sets increases the $n$th power of the total weight by a factor of at most $(1+1/(4n))^n<2$. Yet the product of the weights at $z_1^*,\ldots,z_n^*$ at least doubles. Since the product cannot exceed the $n$th power of the total weight, we obtain a bound of $O(n\log(2W))$ rounds if the initial total weight is $W$.

\topic{Choosing a query}
Write $J_p(t)=\sgn(t)|t|^{p-1}$ for $t\ne0$ and $J_p(0)=0$. By convexity of $|t|^p/p$ and contractivity of $F$,
\begin{equation}\label{eq:idea}
             \sum_i (x_i-F_i(x))J_p(x_i-z_i^*)>0
                   \qquad (x\ne z^*).
\end{equation}
For fixed $x$, inequality~\eqref{eq:idea} is linear in the unknown functions $t\mapsto J_p(t-z_i^*)$, so it continues to hold under convex combinations of tuples consistent with the query. For $1<p<\infty$ this suggests how to choose the next query. Take any such combination consistent with the queries so far and choose a zero of each averaged function, which exists by continuity and the signs at the endpoints. At the resulting point $x$, the left side of~\eqref{eq:idea} vanishes for the combination, ruling it out unless the query succeeds.

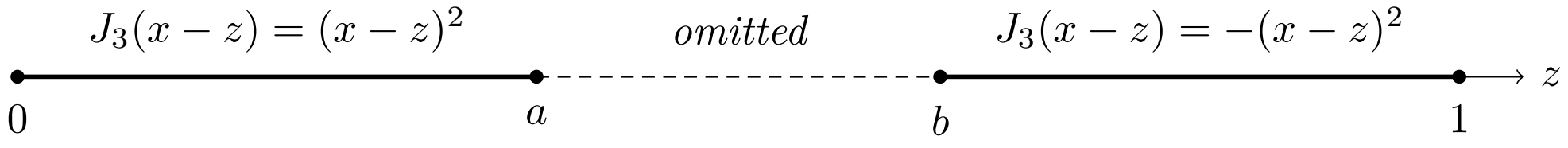
\begin{figure}[htb]
\centering
\begin{tikzpicture}[x=12cm,y=1cm,font=\small]
\draw[line width=1.05pt] (0,0)--(.36,0) (.64,0)--(1,0);
\draw[densely dashed,line width=.45pt] (.36,0)--(.64,0);
\foreach \x/\l in {0/0,.36/a,.64/b,1/1}
  \fill (\x,0) circle (1.65pt) node[below=3pt] {$\l$};
\node at (.18,.39) {$J_3(x-z)=(x-z)^2$};
\node at (.82,.39) {$J_3(x-z)=-(x-z)^2$};
\node at (.5,.39) {\itshape omitted};
\draw[->,thin] (1,0)--(1.045,0) node[right] {$z$};
\end{tikzpicture}
\caption{For $x\in[a,b]$, each $z$ on a solid segment contributes a quadratic in $x$. Only the positions $z\in(a,b)$ are omitted.}
\label{fig:gap}
\end{figure}

For even $p$ the averaged functions are polynomials of degree at most $p-1$. Already for $p=3$, however, the average can have a distinct breakpoint at every candidate position $z$. If we restrict $x$ to $[a,b]$ and omit the positions $z\in(a,b)$, each remaining translate agrees on $[a,b]$ with one of the two quadratics in Figure~\ref{fig:gap}. Three values then determine the average on the entire interval.

For general finite $p>1$, the same observation leads to an approximation by polynomials on successively shorter intervals near $a$ and $b$. How should we choose $[a,b]$? We want it to contain a zero of the average, yet we can afford to omit very little weight. Even the shortest open interval about a prescribed zero could contain the entire weight.

The freedom to choose the average is what makes this possible. For $p\in[1+1/B,B]$ we first approximate each function by $O(H^B)$ chords. The error at an individual sample can be large, but the mean error over the samples is only $O_B(H^{-B-1})$. By varying the coefficients in the average we obtain a comparable bound, up to a factor depending on $n$, on the weight of the positions where the sign is uncertain. The extra factor of $H$ in the denominator pays for the $O(H^B\log H)$ trials needed at fixed $n$, $B$ and $\eps$.

\topic{The case $p=1$}
At $p=1$ an average of signs can jump across zero. We can instead average the displacements over several queries in the same box. Suppose, for instance, that $\E[F(X)-X]=0$ for a distribution on these queries. If every $z_i^*$ lay outside the corresponding interval, the signs in~\eqref{eq:idea} would be constant throughout the box, contradicting~\eqref{eq:idea} upon taking expectations. In Section~\ref{sec:one} we construct such a distribution up to a small error by moving mass along the edges of a grid cell.

\section{A common search for finite exponents}\label{sec:score}
Both parts of the algorithm use the same discretization. With $L=1+\ceil{\log_2(n/\eps)}$ as in Theorem~\ref{thm:main}, let
\[
                   G=(1-2^{-L-1})F,\qquad \Delta=2^{-6BL}.
\]
On each axis we partition $[0,1]$ into closed intervals of length $\Delta$ with disjoint interiors, which we call \emph{labels}. For the analysis, let $z^*$ be the unique fixed point of the contraction $G$, fix a label $I_i^*$ containing $z_i^*$ on each axis, and write $z_i^\circ$ for its midpoint.

\topic{The inequality supplied by a query}
Multiplying a $12BL$-bit oracle reply at $x$ by $1-2^{-L-1}$ gives a point $y$ with $\|y-G(x)\|_\infty\le\Delta^2$. Whenever $\|x-y\|_1\le\eps/2$ we can return $x$, since
\[
         \|x-F(x)\|_1\le\eps/2+n\Delta^2+n2^{-L-1}\le\eps .
\]
Otherwise, for every $z\in\prod_i I_i^*$,
\begin{equation}\label{eq:margin}
             \sum_i(x_i-y_i)J_p(x_i-z_i)\ge 8n\Delta .
\end{equation}
For $p=1$ we may choose any sign in $[-1,1]$ at zero.

Indeed, failure of the test implies $\|x-G(x)\|_p\ge\|x-G(x)\|_1/n>\eps/(4n)$. As $\|G(x)-z^*\|_p\le\|x-z^*\|_p$, we obtain $\|x-z^*\|_p>\eps/(8n)\ge 2^{-L-2}$. By convexity of $|t|^p/p$, the left side of~\eqref{eq:margin} is at least
\begin{align*}
  \frac{\|x-z\|_p^p-\|y-z\|_p^p}{p}
    &\ge\frac{\|x-z^*\|_p^p-\|G(x)-z^*\|_p^p}{p}-3n\Delta\\
    &\ge 2^{-L-1}\frac{2^{-B(L+2)}}{B}-3n\Delta
      \ \ge\ 8n\Delta .
\end{align*}
Replacing $z$ by $z^*$ in both terms and $y$ by $G(x)$ costs at most $3n\Delta$ because $|t|^p/p$ is $1$-Lipschitz on $[-1,1]$. The remaining bounds follow from $(1-2^{-L-1})^p\le1-2^{-L-1}$ and the choice of $\Delta$, using $n\le2^L$ and $B,L\ge2$.

\topic{The algorithm}
Initially every label has weight one. In each round we run the search of Section~\ref{sec:search} for each integer $0\le j<6B^2L$, followed by the search of Section~\ref{sec:one}, keeping the weights fixed throughout. We return the first successful query. If none succeeds, we double each marked label's weight once and clear the marks.

Let $W$ denote the current total weight. The runs of Section~\ref{sec:search} together mark weight at most $W/(8n)$, and Section~\ref{sec:one} marks at most another $W/(8n)$. Both bounds hold for arbitrary replies in the cube. For $p>1$ one of the runs of Section~\ref{sec:search} marks a hidden label on every unsuccessful round. For $p=1$ the same guarantee comes from Section~\ref{sec:one}. Thus after $t$ unsuccessful rounds the product of the hidden weights is at least $2^t$, so
\[
                 2^{t/n}\le W\le (n/\Delta)(1+1/(4n))^t .
\]
Taking logarithms gives $t\le n\log(n/\Delta)/(\log 2-1/4)=O_B(nL)$.

We represent the grid by runs of consecutive labels of equal weight. Each marked range introduces at most two new boundaries, and after $t$ searches the run lengths and weights require $O_B(L)$ and at most $t+1$ bits, respectively. To locate a weighted quantile we sum the weights of successive runs and divide within the last run.

\section{Searching with increasing functions}\label{sec:search}
For each index $j$ we keep a list of candidate positions on each axis. The aim of a stage is to discard at least a quarter of one list. We can afford to discard a hidden position if we have already marked its label, since the mark alone suffices for the weight update.

\subsection{Eliminating an end of a list}
On each axis we maintain a consecutive list of label midpoints, initially the entire list. We fix singleton coordinates at their remaining midpoints and write $A$ for the other axes. For $i\in A$ we rescale the current span $[l_i,l_i+R_i]$ by writing $x_i=l_i+R_it_i$. The hidden midpoint then has coordinate $Z_i=(z_i^\circ-l_i)/R_i$.

By homogeneity, rescaling introduces a factor $R_i^{p-1}$ in $J_p$. Although $p$ is unknown, a constant-factor approximation suffices. For the run with index $j$, let $D_i$ be the smallest power of two at least $R_i^{j/(6BL)}$, computable exactly by comparing $(6BL)$th powers. Consider the \emph{correct} index $j=\lfloor6BL(p-1)\rfloor$. Since $R_i\ge2^{-6BL}$, replacing $p-1$ by $j/(6BL)$ increases the scale by at most a factor of two, as does rounding up to a power of two. Thus
\[
       f_i(t)=\frac{R_i^{p-1}}{D_i}J_p(t-Z_i),
       \qquad \frac14\le\frac{R_i^{p-1}}{D_i}\le1 .
\]
In particular $f_i$ is increasing, takes values in $[-1,1]$, and satisfies $f_i(0)\le0\le f_i(1)$. As long as all hidden midpoints remain, every unsuccessful query gives, by~\eqref{eq:margin},
\begin{equation}\label{eq:row}
                    \sum_{i\in A}(x_i-y_i)D_i f_i(t_i)\ge8n\Delta ,
\end{equation}
since singleton axes contribute zero.

The first and last $\ceil{q/4}$ points of a list of size $q\ge2$ form its two \emph{ends}. In normalized coordinates they lie in $[0,1/4]$ and $[3/4,1]$, respectively, whence
\begin{equation}\label{eq:ends}
 \begin{aligned}
   Z_i\text{ in the left end}  &\quad\Longrightarrow\quad f_i(1/2)\ge 4^{-B},\\
   Z_i\text{ in the right end} &\quad\Longrightarrow\quad f_i(1/2)\le-4^{-B}.
 \end{aligned}
\end{equation}

To test whether an end can contain the hidden midpoint, we impose its inequality in~\eqref{eq:ends} on a table of function values. Since each query couples the axes through~\eqref{eq:row}, even a test on one axis requires a table for \emph{all} active axes. The feasible tables form a polytope, and we call each of them a \emph{witness} for the end. In the run with the correct index the true functions witness every end containing a hidden midpoint as long as no hidden label has been marked. When an end has no witness left, we delete it and rebuild the tables for the shorter lists, keeping all marks.

\topic{The search within a stage}
It suffices to rule out the simultaneous existence of a witness for every end. This is a feasibility problem over the product of the witness polytopes, to which we apply the following bound proved in Appendix~\ref{app:cut}.

\begin{lemma}[Cutting planes]\label{lem:cut}
Let $P\subset[-1,1]^D$ be a shrinking rational polytope and let $0<\rho\le1$ be rational. At a trial point $v$, either return an answer or remove every point of $P$ within maximum distance $\rho$ of $v$. There is a deterministic choice of trial points for which $O(D\log(2D/\rho))$ trials suffice to return an answer or empty $P$. The method uses polynomial bit time apart from the updates, given polynomial-size rational descriptions of the successive polytopes.
\end{lemma}

After an update, $P+[-\rho,\rho]^D$ excludes $v$ and, if nonempty, contains a ball of radius $\rho$. A separating plane is obtained by dualizing the linear program for the distance from $v$ to $P$ in the maximum norm~\cite{gls}.

We use the lemma twice, first to choose a box and then to search inside it. In the first application $P$ is the product of the witness polytopes. A tuple of witnesses \emph{matches} the trial if it lies in the trial cube. Whenever this cube meets $P$, we choose one set of positive weights for averaging the witnesses in any matching tuple. On each axis we find two positions where all these averages are respectively nonpositive and nonnegative, and mark the labels with midpoints strictly between them.

If the search inside the box fails, it gives a linear inequality violated by the average of every matching tuple. Adding this inequality to every witness polytope eliminates the entire trial cube, since a tuple whose members all satisfy the inequality would have an average satisfying it as well.

\subsection{Simultaneous selection of the intervals}\label{sec:mix}
We pay for the box by marking every midpoint strictly between its endpoints on each axis. We therefore sample each list according to weight and look for a change of sign with few samples in between. For a power of two $H\ge4+2B$ chosen in Section~\ref{sec:cost}, we use $O(H^B)$ chords to estimate the sign at $H^{B+1}$ samples per axis.

The samples on an active axis are the weighted quantiles of its list at the midpoints of $H^{B+1}$ equal subintervals of $[0,1]$. We take the first position reaching each level, counting repetitions. Since the empirical and weighted cumulative fractions differ by at most $1/H^{B+1}$, the sample fraction in any interval differs from its fraction of the list weight by at most $2/H^{B+1}$.

Starting with the uniform partition into $H^B$ pieces, we insert every $H$th sample as a partition point. The resulting partition has at most $2H^B$ pieces, each of length at most $H^{-B}$. Its open pieces also have sample fraction at most $H^{-B}$, since none contains a sample of index divisible by $H$.

\topic{The error of the chords}
On an axis let $A_i(t)$ interpolate the true values at consecutive partition points by straight lines. Then
\begin{equation}\label{eq:chords}
               \sum_I\sup_{t\in I}|f_i(t)-A_i(t)|
                         \le (4+2B)/H .
\end{equation}
The pieces at distance less than $H^{-B}$ from $Z_i$ lie within $2H^{-B}$ of it. On each such piece the chord error is at most the increase of $f_i$ across the piece, so their combined contribution is at most $2(2H^{-B})^{1/B}\le4/H$. On the remaining pieces the derivative lies between zero and $BH^{B-1}$ and is monotone on either side of $Z_i$. Since each chord slope lies between the extreme derivatives on its piece, the error there is bounded by $H^{-B}$ times the oscillation of the derivative. The oscillations telescope to at most $BH^{B-1}$ on each side, giving~\eqref{eq:chords}.

\topic{The witness polytopes}
On each axis a table specifies nondecreasing values in $[-1,1]$ at the partition points, starting nonpositive and ending nonnegative. We again write $A_i$ for the resulting linear interpolant. The table also assigns an error allowance in $[0,1]$ to each open piece, with sum at most $(4+2B)/H$ on that axis. Writing $e_i(t)$ for this allowance on the piece containing $t$, and setting it to zero at partition points, we obtain the bounds
\[
                L_i(t)=A_i(t)-e_i(t),\qquad U_i(t)=A_i(t)+e_i(t).
\]
These bounds are linear in the table entries. By~\eqref{eq:chords} the true functions admit such a table. Since interpolation is exact at partition points, only the sample fractions of the open pieces enter the average error allowance, which is at most
\[
                 H^{-B}(4+2B)/H=(4+2B)/H^{B+1}.
\]

For each end we impose the corresponding inequality in~\eqref{eq:ends} on $A_i(1/2)$, which is a table entry since $H$ is a power of two. This completes the description of the initial witness polytopes. We apply Lemma~\ref{lem:cut} to their product in dimension $O(n^2H^B)$ with trial radius $1/(8H^{B+1})$.

\topic{Testing signs}
Choose a matching tuple by linear programming and denote the chord and allowance of its witness for end $e$ on axis $i$ by $A_{ie}$ and $e_{ie}$. Let $\widehat A_{ie}(t)$ be $A_{ie}(t)$ rounded to the nearest multiple of $H^{-B-1}$, breaking ties consistently. At every sample some rounded value has magnitude at least $4^{-B}/2$. Indeed, monotonicity and~\eqref{eq:ends} give this bound for the left witness of axis $i$ when $t\ge1/2$ and for the right witness when $t<1/2$.

For weights $1\le w_e<2$ consider
\[
       S_i(t)=\sum_e w_e\widehat A_{ie}(t),\qquad
       E_i(t)=2\sum_e\big(H^{-B-1}+e_{ie}(t)\big).
\]
For \emph{every} matching tuple, the weighted sums of both its lower and upper bounds lie in $[S_i(t)-E_i(t),S_i(t)+E_i(t)]$. In units of $H^{-B-1}$, the chords of two matching tuples differ by at most $1/4$, rounding costs at most $1/2$, and the allowances differ by at most $1/4$. There are at most $2n$ ends, so the average of $E_i$ over the samples is $O_B(n/H^{B+1})$.

\begin{figure}[htb]
\centering
\begin{tikzpicture}[x=1cm,y=1cm,font=\small]
\draw[->,thin] (0,-1.23)--(0,1.34) node[left] {$S_i(t)$};
\draw[->,thin] (0,0) node[left] {$0$}--(11.65,0) node[right] {$t$};
\foreach \x/\l in {4.25/a_i,7.1/b_i}
  \draw[dashed,thin] (\x,1.13)--(\x,-1.16) node[below=1pt] {$\l$};
\foreach \x/\y/\d in {.62/-.94/.19,1.92/-.78/.32,3.08/-.56/.18,4.25/-.4/.22,5.2/-.14/.4,6.2/.10/.32,7.1/.39/.2,8.38/.53/.23,9.71/.77/.17,10.94/.99/.25}{
  \draw[line width=.65pt] (\x,\y-\d)--(\x,\y+\d)
         (\x-.10,\y-\d)--(\x+.10,\y-\d)
         (\x-.10,\y+\d)--(\x+.10,\y+\d);}
\foreach \x/\y in {.62/-.94,1.92/-.78,3.08/-.56,4.25/-.4,7.1/.39,8.38/.53,9.71/.77,10.94/.99}
  \fill (\x,\y) circle (1.8pt);
\foreach \x/\y in {5.2/-.14,6.2/.10}
  \draw[fill=white,line width=.7pt] (\x,\y) circle (2.15pt);
\node at (5.675,.94) {$(a_i,b_i)$};
\end{tikzpicture}
\caption{Each bar represents $[S_i(t)-E_i(t),S_i(t)+E_i(t)]$. Open circles indicate bars containing zero. The last bar strictly below zero and the first strictly above zero determine $a_i$ and $b_i$, respectively.}
\label{fig:bracket}
\end{figure}
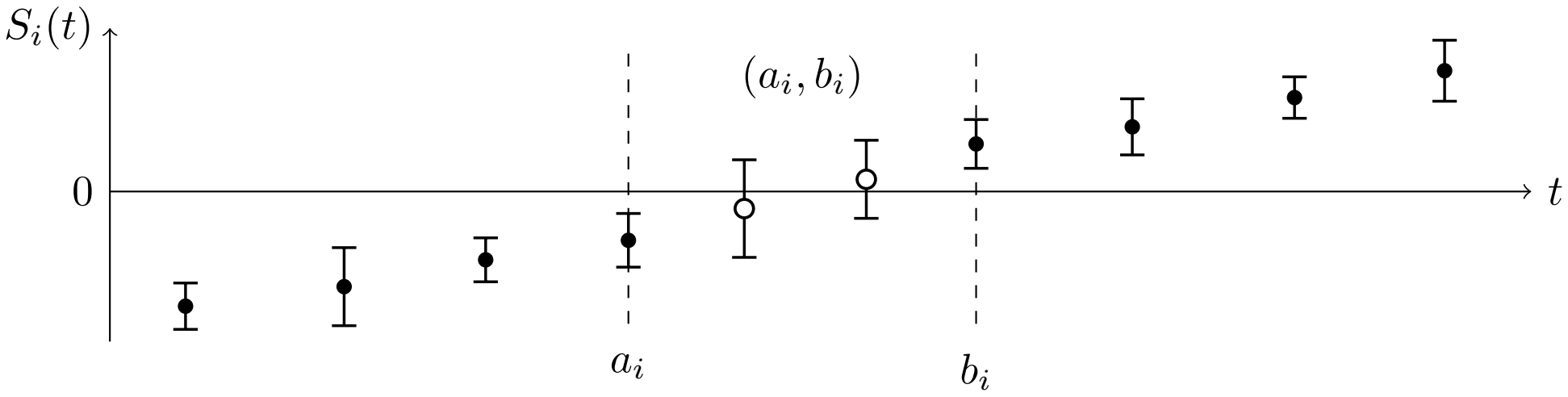

Let $a_i$ be the last interior sample with $S_i<-E_i$ and $b_i$ the first with $S_i>E_i$, using $0$ and $1$, respectively, if the corresponding sample does not exist. By monotonicity of $S_i$, we have $a_i<b_i$ and every intervening sample is uncertain, i.e., $|S_i|\le E_i$. For the table obtained by averaging any matching tuple with weights proportional to $w_e$, it follows that
\begin{equation}\label{eq:signs}
                         U_i(a_i)\le0\le L_i(b_i).
\end{equation}
Here the signs at $0$ and $1$ follow from the table constraints (Figure~\ref{fig:bracket}).

\topic{Choosing the weights}
To bound the weight of the uncertain samples, first choose the $w_e$ independently and uniformly among the multiples of $H^{-B-1}$ in $[1,2)$. At a given sample, condition on all but one weight whose coefficient has magnitude at least $4^{-B}/2$. The remaining possible values of $S_i(t)$ are spaced by at least $4^{-B}/(2H^{B+1})$, so counting those in an interval of length $2E_i(t)$ gives
\[
              \Pr\{|S_i(t)|\le E_i(t)\}
                          \le H^{-B-1}+4^{B+1}E_i(t).
\]
Averaging over the samples on each axis bounds the expected fraction of uncertain samples by $O_B(n/H^{B+1})$. The sum of these fractions weighted by their respective list weights therefore has expectation $O_B(nW/H^{B+1})$.

We obtain the same bound deterministically by fixing one weight at a time to minimize the conditional expectation of this sum. To compute it, observe that $H^{2B+2}S_i(t)$ is a sum of at most $2n$ integers of magnitude at most $2H^{2B+2}$. For each sample we count the assignments of the unfixed weights by their sum, starting with a single way of obtaining the fixed contribution. Each additional weight gives one shifted copy of the current counts for each of its possible contributions. Adding these copies requires only polynomially many entries of $O_B(n\log H)$ bits each.

We now mark the labels in the current lists whose normalized midpoints lie in $(a_i,b_i)$ on their respective axes. Since all intervening samples are uncertain and passing to the actual list weights costs at most $2W/H^{B+1}$ more, the weight marked on this trial is $O_B(nW/H^{B+1})$.

\subsection{Local interpolation and the choice of queries}\label{sec:inner}
Marking the open intervals lets us exclude the only possible singularity of each function from the interior of its interval. Indeed, unless we have already marked a hidden label,
\[
                          Z_i\notin(a_i,b_i)\quad(i\in A).
\]
We can now approximate $f_i$ to within $\Delta$ on $[a_i,b_i]$ using only $O_B(L^2)$ values.

\topic{Interpolation}
Starting with the two halves of $[a_i,b_i]$, successively bisect the piece adjacent to each outer endpoint until its length is at most $\Delta^B$. On these two terminal pieces a chord suffices. Indeed, over length $l$ on one side of $Z_i$, the variation is at most $l^{p-1}$ for $p\le2$ by subadditivity, and at most $Bl$ for $p\ge2$ by the mean value theorem. Both bounds give error at most $\Delta$ on the terminal pieces.

Bisect each remaining piece once more, so that its length is at most half its distance from $Z_i$. We interpolate at $q$ equally spaced nodes per piece, taking $q$ minimal with $2^B2^{-q}\le\Delta$ and sharing the endpoint nodes to obtain a continuous interpolant. The derivative bound
\[
     \frac{|f_i^{(q)}(t)|}{q!}
        \le |t-Z_i|^{-q}\prod_{j=1}^q\frac{|p-j|}{j}
        \le 2^B |t-Z_i|^{-q}
\]
follows by bounding the product through $\lfloor p\rfloor$ by $\binom B{\lfloor p\rfloor}$ and each subsequent factor by one. The interpolation remainder contains $q$ factors bounded by the piece length, so the error is at most $2^B2^{-q}$. There are $O_B(L)$ pieces with $O_B(L)$ nodes each.

\topic{The local program}
For node values in $[-1,1]$, write $P_i(t)$ for the interpolant on axis $i$. As a linear function of these values it has coefficient one-norm at most $q^q$, by bounding each numerator in the Lagrange formula by the piece length and each denominator below by the node spacing.

Initially $K$ is the box of all node values. We apply Lemma~\ref{lem:cut} to the portion of $K$ satisfying
\begin{equation}\label{eq:local-sign}
                        P_i(a_i)\le0\le P_i(b_i)\quad(i\in A)
\end{equation}
with radius $\Delta/(2q^q)$. When the trial cube meets this set, we choose a point in the intersection by linear programming and use bisection to find $t_i$ with $|P_i(t_i)|\le\Delta$ on each axis.

The initial bracket has dyadic endpoints in the original coordinates. On a piece of normalized length $l$, differentiating the Lagrange products gives $|P_i'|\le q^{q+2}/l$. Since $l\ge2^{-O_B(L)}$ on every piece, $O_B(L\log(2L))$ bisections suffice for any choice of the node values in $[-1,1]$.

We query $x_i=l_i+R_it_i$ on the active axes, keeping the singleton coordinates fixed. On failure we add to $K$ the inequality
\begin{equation}\label{eq:localrow}
                  \sum_{i\in A}(x_i-y_i)D_iP_i(t_i)\ge4n\Delta .
\end{equation}
Throughout the trial cube each interpolant is within $\Delta$ of the chosen one, so the left side is at most $2n\Delta$. At the true node values it is at least $7n\Delta$ by~\eqref{eq:row}. The new row thus removes the trial cube while retaining the true node values in $K$. Since there are $O_B(nL^2)$ variables and $\log(q^q/\Delta)=O_B(L\log(2L))$, Lemma~\ref{lem:cut} gives either a successful query or infeasibility of~\eqref{eq:local-sign} over $K$ in polynomially many trials.

\topic{Eliminating the local variables}
We have kept the sign conditions separate from $K$ because they concern the average of the witnesses, whereas the rows of $K$ hold for the true functions. If $K$ is empty we may discard all witnesses. Otherwise, infeasibility of~\eqref{eq:local-sign} over $K$ gives nonnegative coefficients $\lambda_i,\mu_i$ such that
\[
                   \sum_{i\in A}\big(\lambda_iP_i(a_i)-\mu_iP_i(b_i)\big)\ge1
                         \qquad(P\in K).
\]
Indeed, minimizing the maximum of the $P_i(a_i)$ and $-P_i(b_i)$ over the compact polytope $K$ gives a positive optimum. The coefficients above are the dual weights divided by this optimum.

We add to every witness program the inequality
\begin{equation}\label{eq:outerrow}
                  \sum_{i\in A}\big(\lambda_iU_i(a_i)-\mu_iL_i(b_i)\big)\ge1 .
\end{equation}
For the true table, the interpolant through the true node values belongs to $K$ and satisfies
\[
       U_i(a_i)\ge f_i(a_i)=P_i(a_i),\qquad
       L_i(b_i)\le f_i(b_i)=P_i(b_i).
\]
The nonnegativity of $\lambda_i,\mu_i$ therefore gives~\eqref{eq:outerrow}. On the other hand, the average of any matching tuple has left side at most zero by~\eqref{eq:signs}, so at least one witness in that tuple is eliminated.

\subsection{Bounding the total weight and running time}\label{sec:cost}
Every stage with an active axis ends in a successful query or the deletion of at least a quarter of one list, by Lemma~\ref{lem:cut}. At the correct index, as long as no hidden label has been marked, the true table witnesses every end containing a hidden midpoint by~\eqref{eq:ends} and survives every cut~\eqref{eq:outerrow}. Thus deleting an end with no witness preserves all hidden midpoints. After $O_B(nL)$ stages the lists are singletons and we query the remaining vector. If no hidden label has been marked, this vector is $z^\circ$ at the correct index, so failure would contradict~\eqref{eq:margin} at $z=z^\circ$.

Summing over the $O_B(L)$ runs, the stages in each run and the outer trials in each stage, we obtain the following bound on the total weight marked over all indices $j$,
\begin{equation}\label{eq:bill}
   O_B(nL^2)\cdot O_B\big(n^2 H^B\log(2nH)\big)
           \cdot O_B\big(nW/H^{B+1}\big)
      = O_B\left(\frac{n^4L^2\log(2nH)}{H}\right) W .
\end{equation}
Starting with the smallest power of two $H\ge4+2B$, we double $H$ and restart the runs for all indices $j$ with unchanged weights and no marks whenever the proposed union would exceed $W/(8n)$. By~\eqref{eq:bill}, $H$ remains polynomial in $n,L$ for fixed $B$.

The uniform bound on bisection depth gives polynomial bit lengths for the local rows independently of earlier solutions. Since each row~\eqref{eq:outerrow} comes from a dual vertex solution on these local data, the same bound up to polynomial factors follows by Cramer's rule for the outer programs. There are only polynomially many rows, so the linear programs, sample computations and weight updates together take polynomial bit time.

\section{Searching with signs}\label{sec:one}
At $p=1$ we can exploit the fact that each sign is constant on either side of the hidden position. Write $r(x)=y-x$, using the first scaled reply $y$ at each vertex $x$ as in Section~\ref{sec:score}. We seek a box $\mathcal C$ and a distribution on its queried vertices with
\begin{equation}\label{eq:cert}
                        \|\E r(X)\|_1\le\Delta .
\end{equation}
Indeed, if all queries failed, some $I_i^*$ must lie entirely in $\mathcal C_i$. Otherwise we could choose $z_i\in I_i^*\setminus\mathcal C_i$ for each $i$, making the sign vector of $z-X$ constant throughout the box. Averaging~\eqref{eq:margin} would then give $8n\Delta\le\sgn(z-X)^\top\E r(X)\le\Delta$.

\topic{Choosing the cells}
Assigning each label's weight to its midpoint, we cut each axis at the distinct quantiles $j/(8n)$, $1\le j<8n$, taking the first midpoint at which the cumulative fraction reaches each level. Between successive boundaries the open interval has at most $1/(8n)$ of the axis weight. Since a cut through the midpoint splits the corresponding label, every label contained in a cell interval has its midpoint strictly inside. Thus a cell satisfying~\eqref{eq:cert} lets us mark all labels contained in its respective intervals at cost at most $W/(8n)$.

Consider an edge from $x$ to $x'$ in direction $s_i\in\{-1,1\}$ on axis $i$. For $D=r(x')-r(x)$, the one-norm contraction gives
\begin{equation}\label{eq:edge}
                          -s_iD_i\ge\sum_{j\ne i}|D_j| .
\end{equation}
To see this, write $l\ge\Delta/2$ for the edge length. The stored replies differ by at most $(1-2^{-L-1})l+2n\Delta^2\le l$ in one-norm, so subtracting the edge vector gives~\eqref{eq:edge}. We test~\eqref{eq:edge} on each edge used and stop this procedure with no marks if a test fails.

\subsection{Transport along edges}
Starting at any grid vertex, we maintain a distribution $\mu$ on at most $2n+1$ vertices of a single cell. A natural move would send all the mass to the face indicated by the largest component of the mean displacement. This component could then reverse sign, sending us straight back. We choose the amounts to move so that a reversal on such an axis forces a decrease in the one-norm of the mean.

\topic{Normalization}
We test~\eqref{eq:cert} in the original units, starting with the initial point mass. While this test fails, we begin a phase by scaling all displacements by a common power of two to bring the one-norm of their mean into $[16n^2,32n^2)$. The factor is at most $32n^2/\Delta$ by the stopping rule~\eqref{eq:cert}. The phase ends once the scaled norm has fallen by at least $1/(16n)$ from its initial value.

In the units of the phase let $v=\E_\mu r(X)$ and $s_i=\sgn v_i$, with $\sgn 0=1$. We set aside up to one unit of each component in its current direction, writing $h_i=s_i\min(1,|v_i|)$. We call $h$ the reserve. By measuring distance to $h$, we can charge any loss of this reserve to a decrease in $\|v\|_1$.

For each $x$ in the support, let $T_ix$ be its projection onto the face in direction $s_i$ on axis $i$. We query these vertices and choose the amounts $a_{xi}$ of mass to move, for pairs with $T_ix\ne x$, by solving
\begin{equation}\label{eq:move}
\begin{aligned}
 \text{maximize}\quad &\sum_{x,i} a_{xi}\\
 \text{subject to}\quad &0\le a_{xi}\le\mu(x),\\
 &\|w-h\|_1\le\|v-h\|_1,\qquad
 w=v+\sum_{x,i}a_{xi}\big(r(T_ix)-r(x)\big).
\end{aligned}
\end{equation}
We average the proposals over the $n$ axes, which is why each axis may use the full mass at $x$. Linearizing the absolute values gives a bounded polytope containing the zero move, and we choose an optimal vertex.

The objective in~\eqref{eq:move} forces every axis with signed displacement above the reserve to use its full share of the mass,
\begin{equation}\label{eq:full}
        s_iw_i>1 \quad\Longrightarrow\quad
        a_{xi}=\mu(x)\quad\text{for every }x\text{ with }T_ix\ne x .
\end{equation}
Indeed, increasing a nonsaturated $a_{xi}$ slightly when $s_iw_i>1$ decreases $|w_i-h_i|$ at rate $-s_iD_i$, where $D=r(T_ix)-r(x)$. By~\eqref{eq:edge} this covers the total rate of increase on the other axes, so the objective would improve while preserving feasibility.

\topic{One step}
\begin{enumerate}
\item Choose $j$ maximizing $|w_j|$ and send $a_{xi}/n$ units from $x$ to $T_ix$, leaving the remaining mass in place. Reduce the support as described below, preserving the new mean $\bar v=(1-1/n)v+w/n$ and the face probabilities.
\item If $|\bar v_j|\ge1$, query the vertices obtained by moving the entire distribution to the face in the direction of $\bar v_j$ on axis $j$. Accept the move and enter the neighboring cell if the resulting mean still has component at least one in that direction. On the boundary of the cube an outward move fails this test because the replies lie in the cube.
\end{enumerate}
We test~\eqref{eq:cert} after each operation and the phase condition after each step. An accepted face move also satisfies the norm constraint in~\eqref{eq:move} with the reserve recomputed at $\bar v$. Indeed, the signed displacement on axis $j$ stays at or above the reserve, and summing~\eqref{eq:edge} over the mass moved bounds the increases elsewhere by the decrease on $j$.

\subsection{Length of a phase}
Both operations take $v$ to $(1-\alpha)v+\alpha w$ with $\|w-h\|_1\le\|v-h\|_1$, where $\alpha=1/n$ for the average and $\alpha=1$ for an accepted face move. By convexity and the triangle inequality, the drop $d$ in the norm of the mean satisfies
\begin{equation}\label{eq:drop}
 d\ge \alpha(\|v\|_1-\|w\|_1)
    \ge \alpha\sum_i\big(|w_i-h_i|+|h_i|-|w_i|\big)\ge0 .
\end{equation}
Each summand is twice the length of the part of the segment from $0$ to $h_i$ missing from the segment from $0$ to $w_i$. Thus, as long as the norm has barely decreased, a component that has reached magnitude one can lose very little of its reserve.

Up to any step that leaves the phase unfinished, the total drop is less than $1/(16n)$. Since $\alpha\ge1/n$, summing~\eqref{eq:drop} over these operations bounds the total missing length on all axes by $1/32$. Call an axis active once its mean component reaches magnitude one. From that point on, each operation reduces the unit reserve by at most the missing length on that axis, as averaging with the old mean preserves this lower bound. The component therefore retains its sign and has magnitude greater than $31/32$ throughout the rest of the unfinished phase.

By~\eqref{eq:drop} the auxiliary vector $w$ in~\eqref{eq:move} has norm at least $\|v\|_1-nd>8n^2$, whence $|w_j|>8n$. If $j$ was inactive, it becomes active as $|\bar v_j|>8-1=7$, accounting for at most $n$ steps. Otherwise $w_j$ has the preserved sign and $|\bar v_j|>8$. By~\eqref{eq:full}, selecting $j$ therefore reduces the mass on its rear face by a factor at most $1-1/n$. Between selections this mass cannot increase while the axis stays in the same interval.

After $O(n\log(n/\Delta))$ selections in one interval, at most $\Delta/(64n^2)$ mass remains on the rear face. Moving it all to the forward face changes the scaled mean component by at most one, since each scaled displacement component has magnitude at most $32n^2/\Delta$. The face move is therefore accepted. As each of the $n$ axes visits at most $8n$ intervals after activation, a phase lasts $O_B(n^3L)$ steps.

\topic{Exact probabilities}
After averaging we choose a vertex of the polytope of distributions on the resulting support with the same expectation of $(1,r(X),X)$. The first coordinate fixes the total mass, the next $n$ preserve the mean displacement and the last $n$ preserve all face probabilities, since each $X_i$ takes only the two endpoint values of its interval. The columns at positive masses must be linearly independent, as a dependence would allow a small perturbation in either direction. Hence at most $2n+1$ vertices remain.

Using masses as variables in~\eqref{eq:move} keeps the current probabilities on the right-hand side, where they enter linearly once the signs and the coordinates clipped at one are fixed. If $Q$ is their common denominator, clearing the dyadic factors from the grid points and scaled replies leaves right-hand sides in $Q^{-1}\mathbb Z$. By Cramer's rule, a vertex solution has a common denominator dividing $Q$ times the absolute determinant of an integer basis matrix. This determinant has polynomial bit length in $n,L$ independently of $Q$, both in~\eqref{eq:move} and in the support reduction. Averaging contributes only a further factor of $n$, so bit lengths grow additively over the steps.

Since a completed phase reduces the original norm by a fraction at least $1/(512n^3)$ and the initial norm is at most $n$, we need $O_B(n^3L)$ phases per search. With $O(n^2)$ evaluations per step and $O_B(nL)$ searches, the sign procedure uses $O_B(n^9L^3)$ evaluations and polynomial bit time outside the oracle. When $p=1$ is known, this procedure alone suffices with $B=2$.

\section{Proof of Theorem~\ref{thm:main}}\label{sec:end}
Fix a finite exponent satisfying the promise. For $p>1$ the run with the correct index in Section~\ref{sec:search} marks a hidden label on every unsuccessful search. For $p=1$ all edges satisfy~\eqref{eq:edge}, so the distribution in Section~\ref{sec:one} gives the same guarantee. Since the union of the marks weighs at most $W/(4n)$, the product argument of Section~\ref{sec:score} bounds the number of unsuccessful searches by $O_B(nL)$. This proves the uniform assertion for finite exponents.

The theorem for finite $p$ follows from $\|\cdot\|_p\le\|\cdot\|_1$ by taking $B=2$ for $p=1$ and any integer $B\ge\max\{2,p,1/(p-1)\}$ otherwise.

For $p=\infty$ apply the nonexpansive case of~\cite[Theorem~8]{max} to
$H(u)=2F((u+\mathbf 1)/2)-\mathbf 1$ on $[-1,1]^n$. An evaluation of $F$ at precision $b+1$ simulates a query to $H$ at precision $b$. Given the resulting dyadic $u$ with residual at most $\eps$, we query and return $x=(u+\mathbf1)/2$, whose residual is at most $\eps/2$. \hfill$\square$

\clearpage
\appendix
\section{The cutting-plane bound}\label{app:cut}
We prove Lemma~\ref{lem:cut} by a variant of Vaidya's volumetric center method~\cite{vaidya}. Since we count calls to the update procedure, we can afford to compute each trial point by the ellipsoid method. Adding a quadratic term to the potential keeps this computation bounded as old cuts are discarded.

\subsection{Choosing a center}
Whenever the target $P+[-\rho,\rho]^D$ is nonempty, it lies in $[-2,2]^D$ and contains a ball of radius $\rho$. We maintain an initially empty list of strict inequalities $a_i^\top x<b_i$ containing the target, normalized so that $\|a_i\|_\infty=1$. At an interior point $x$ let
\[
        v_i=\frac{a_i}{b_i-a_i^\top x},\qquad
        M=I+\sum_i v_iv_i^\top,\qquad
        F(x)=\tfrac12\|x\|_2^2+\tfrac12\log\det M .
\]
We take as potential the minimum of $F$ over the strict inequalities, which exists since $F$ tends to infinity both at the boundary and at infinity. Write
\[
       \sigma_i=v_i^\top M^{-1}v_i,\qquad
       \mu=\min\big(\{1\}\cup\{\sigma_i\}_i\big).
\]
Cauchy--Schwarz gives $(v_i^\top z)^2\le\sigma_i z^\top Mz$. Also $\sigma_i\le1$ since $v_iv_i^\top\preceq M$, and $\sum_i\sigma_i=\operatorname{tr}(I-M^{-1})\le D$.

Write $u_i=v_i^\top z$. If $x+z$ is feasible, then
\begin{equation}\label{eq:det}
  F(x+z)-F(x)\ge x^\top z+\tfrac12\|z\|_2^2-\sum_i\sigma_i\log(1-u_i).
\end{equation}
To see this, form the matrix with columns the unit vectors and the $v_i$. Its product with its transpose is $M$, so Cauchy--Binet expresses $\det M$ as the sum of its squared maximal minors. Give each minor probability proportional to its square. The probability that it uses column $v_i$ is precisely $\sigma_i$, since deleting that column multiplies the determinant by $1-\sigma_i$. Moving to $x+z$ scales column $v_i$ by $(1-u_i)^{-1}$. The determinant ratio is therefore the expected squared product of the scale factors in a random minor, and~\eqref{eq:det} follows by concavity of the logarithm.

Differentiating at zero gives $g=\nabla F(x)=x+\sum_i\sigma_i v_i$. Since $-\log(1-u)\ge u$, inequality~\eqref{eq:det} also proves
\[
             F(x+z)\ge F(x)+g^\top z+\tfrac12\|z\|_2^2 .
\]
We evaluate the following update at an interior point $x$ with $\|g\|_2\le\min(\mu,10^{-8})$.

\topic{Update rule}
If $\mu\le10^{-10}$ we delete a row attaining $\mu$. Otherwise we use $x$ as a trial, stopping on an answer or an empty target. Given a separating cut $a^\top(y-x)\le0$, we retain the relaxed inequality $a^\top(y-x)<s$, choosing a dyadic $s>0$ by squared comparisons so that
\[
                w=a/s,\qquad 10^{-8}\le r=w^\top M^{-1}w\le2\cdot10^{-8}.
\]
Relaxation keeps the updated target strictly inside the new halfspace. As we add a row only when every $\sigma_i>10^{-10}$ and their sum is at most $D$, at most $10^{10}D+1$ rows are retained.

\subsection{Change in the minimum}
Write $F'$ for the function after an update and $g'$ for its gradient at the old center $x$. To estimate how far $F'$ can fall below $F'(x)$, measure a displacement $z$ by
\[
             b^2=\|z\|_2^2+\sum_i\sigma_i u_i^2\ge\mu z^\top Mz .
\]
We first bound $|{g'}^\top z|$ in terms of $b$ using the rank-one inverse formula.

\topic{Addition}
The new row has coefficient $r/(1+r)$, while each old coefficient $\sigma_i$ decreases by $c_i=(v_i^\top M^{-1}w)^2/(1+r)$. Since $\sum_i v_iv_i^\top\preceq M$, these decreases sum to at most $r$. Also $c_i\le r\sigma_i$ by Cauchy--Schwarz, whence
\[
         \left|\sum_i c_i u_i\right|^2
            \le\sum_i c_i\sum_i c_i u_i^2\le r^2 b^2 .
\]
The new term has magnitude at most $r|w^\top z|\le r\sqrt{r/\mu}\,b$. Including the initial gradient gives $|{g'}^\top z|\le17rb$, since $r/\mu\le200$.

\topic{Deletion}
If $w$ is the deleted $v_i$, the remaining coefficients increase by $(v_i^\top M^{-1}w)^2/(1-\mu)$. As above, their contribution to the change is bounded by $\mu b/(1-\mu)$. The deleted term contributes at most $\mu b$ since $(w^\top z)^2\le\mu z^\top Mz\le b^2$. Together with $|g^\top z|\le\mu b$ this gives $|{g'}^\top z|\le4\mu b$.

\topic{Recentering}
The updated quadratic form is at least $b^2/2$, since addition retains at least $1-r$ of each old coefficient and deletion removes at most $\mu b^2$ while increasing all remaining coefficients. For $z^\top Mz\le1/4$ the old and new normalized inner products have magnitude at most $1/2$. Applying~\eqref{eq:det} to the updated system with $-\log(1-u)\ge u+u^2/4$ on this interval gives
\[
             F'(x+z)-F'(x)\ge -c b + b^2/8,\qquad
 c=\begin{cases}17r&\text{on addition},\\4\mu&\text{on deletion}.\end{cases}
\]
On the boundary $b\ge\sqrt\mu/2>8c$, so by convexity the minimum lies inside. Completing the square bounds the loss by $2c^2$.

By the determinant lemma, $F'(x)-F(x)$ equals $\tfrac12\log(1+r)$ on addition and $\tfrac12\log(1-\mu)$ on deletion. Subtracting the loss and using $\min F\le F(x)$ shows that an addition increases the minimum by at least $r/4\ge10^{-8}/4$, while a deletion decreases it by at most $2\mu\le2\cdot10^{-10}$.

As long as the target is nonempty, the center of its radius-$\rho$ ball has norm at most $2\sqrt D$ and every normalized row there has norm at most $1/\rho$. Thus the minimum never exceeds
\[
        2D+\tfrac D2\log\big(1+(10^{10}D+1)/\rho^2\big)
                      =O(D\log(2D/\rho)).
\]
Since the minimum starts at zero and deletions cannot outnumber additions, the trial bound follows.

\subsection{Finding the center with rational arithmetic}
By the rational ellipsoid bound~\cite[pp.~64--101]{gls}, a sequence of central cuts starting with a ball of radius $R$ and retaining a common ball of radius $\delta$ has length polynomial in $D$ and $\log(R/\delta)$. We apply this bound to the search for a point satisfying the gradient test.

Let $U=O(D\log(2D/\rho))$ be an integer upper bound on the preceding display, obtained by rounding logarithms up using binary lengths. The minimizer $x_*$ has norm at most $\sqrt{2U}$. We search in the ball of radius $4(U+1)$ about zero, cutting back to the ball when necessary. Whenever a row has slack below $2^{-4(U+1)}$, we use its halfspace shifted to pass through the trial point. Otherwise, if the gradient test fails, we cut by $g^\top(y-x)\le0$.

Since $M\succeq I$, all offsets $s$ are at most $10^4\sqrt D$, giving a bound of $(4(U+1)+10^4)\sqrt D$ on the magnitude of each right side. At $x_*$ we have
\[
                 1+\|v_i\|_2^2\le\det M\le e^{2U}.
\]
Every slack at $x_*$ is therefore at least $e^{-U}$. Throughout the ball of radius $2^{-4(U+1)}$ about $x_*$ all slacks are between $2^{-O(U)}$ and $2^{O(U)}$. In particular $\mu\ge2^{-O(U)}$ there, since $\|a_i\|_2\ge1$ and $\|M\|_2\le2^{O(U)}$.

On this ball the gradient $g=x+\sum_i(v_i^\top M^{-1}v_i)v_i$ is $2^{O(U)}$-Lipschitz. Indeed, the derivative of each $v_i$ is $v_iv_i^\top$, and differentiating $M^{-1}$ gives $dM^{-1}=-M^{-1}(dM)M^{-1}$ with $\|M^{-1}\|_2\le1$. The bound follows by the product rule and the bound on the number of rows. As $g(x_*)=0$, every point in a ball of radius $2^{-O(U)}$ about $x_*$ passes the test.

The row cuts retain a ball of radius $2^{-O(U)}$ about $x_*$ by the slack bound. Whenever we test the gradient, the slack threshold guarantees $\|g\|_2\le2^{O(U)}$ throughout the search region. For a failed test, strong convexity at $x$ and $x_*$ gives
\[
       g^\top(x-x_*)\ge \|x-x_*\|_2^2 .
\]
Since the test passes near $x_*$, the right side is at least $2^{-O(U)}$. Dividing by $\|g\|_2$ shows that every gradient cut also retains a common ball of radius $2^{-O(U)}$ about $x_*$.

Trying radii $2^{-1},2^{-2},2^{-4},\ldots$ in the ellipsoid bound therefore yields a center by the time the exponent reaches $O(U)$. The rational ellipsoid method rounds the trial points to polynomial bit length in $D$ and the exponent. At an accepted center the slack threshold bounds $\|M\|_2$ by $2^{O(U)}$, so a dyadic offset $s$ of polynomial bit length suffices. Recomputing the matrices from the retained rational rows and the current point thus takes polynomial bit time.

\end{document}